# Active thermofluidic transport driven by living microswimmers

Nilanjan Mondal[1], Soumitree Mishra[1] and Anupam Sengupta[1,2&3*]

[1]Physics of Living Matter, Department of Physics and Materials Science, University of Luxembourg, Luxembourg

[2]Institute for Advanced Studies, University of Luxembourg, Luxembourg

[3]Institute of Microbiology, Department for Environment, Constructions and Design, University of Applied Sciences and Arts of Southern Switzerland (SUPSI), Switzerland

*Email: anupam.sengupta@uni.lu

**Funding:** Funded by the European Union (ERC Consolidator Grant, MicroPAS, 101231075). Views and opinions expressed are however those of the authors only and do not necessarily reflect those of the European Union or the European Research Council Executive Agency. Neither the European Union nor the granting authority can be held responsible for them. This work received further support of the FNR Luxembourg’s PRIDE Doctoral Training Unit ACTIVE (Active Phenomena Across Scales in Biological Systems, PRIDE19/14063202/ACTIVE), as well as funding from the University of Luxembourg.

**Author Contributions:** A.S conceptualized, developed the research plan, and directed all parts of the project. S.M carried out experiments, and analyzed data. N.M performed all simulations and post analyses under the supervision of A.S. N.M & S.M prepared figures and tables with inputs from A.S. All authors wrote the paper.

**Competing interests:** Authors declare no competing interests.

**Data and materials availability:** Data and codes are available in the main as well as the supplementary files accompanying the article.

# ABSTRACT

Self-propelled particles are being increasingly explored for mixing and thermal management, yet the potential of living microswimmers to enhance heat transfer through collective dynamics remains largely unexplored. Recent studies have proposed the potential of gravitactic microorganisms in thermofluidic transport by leveraging bioconvection, a form of active, self-generated multiscale emergent flow. Here, using numerical modelling based on experimental data, we investigate how bioconvection, under different external thermal gradients, initiates and drives thermofluidic transport. From experimentally measured swimming characteristics of gravitactic microswimmers, we develop a finite volume model that incorporates microbial orientation dynamics through a first-moment closure of the Fokker–Planck equation. We identify the motility conditions under which gravitactic microbes generate stable bioconvective flows, and investigate how these flows influence thermal mixing and heat transfer under imposed temperature gradients and confinements. Across a range of thermal and bioconvective Rayleigh numbers (a dimensionless number that captures relative effects of buoyancy, viscosity and thermal diffusivity on fluid flow), bioconvection enhances heat transfer by up to 31%, with local Nusselt numbers (a dimensionless number that captures comparative effects of convective versus conductive heat transfer) increasing by up to 60% within upwelling regions, relative to bioconvection-free systems. Interestingly, bioconvection promotes heat transfer even when the thermal Rayleigh number exceeds the critical threshold for natural convection. Our findings demonstrate how collective microbial swimming can enhance thermal transport, demonstrating a promising avenue toward harnessing living microorganisms for novel heat transfer and sustainable thermal management applications.

# 1. INTRODUCTION

Bioconvection, a well-known phenomenon in active matter systems in which upward-swimming microbial populations drive hydrodynamic instabilities, has been extensively studied [1,2]. This collective behaviour by living microswimmers leads to mixing of the physical environment, enhancing the transport of key resources, such as dissolved molecules and nutrients [3–6]. While diel vertical migration (DVM) is considered a primary migration strategy [7,8] governed by photosynthetic microbes to shuttle between nutrient-rich bottom layers during the night and well-lit surface layers during the day [9,10], bioconvection enables cells to periodically access resources across different depths through collective flows driven by gyrotactic migration [11,12]. Beyond the collective motion of the bioconvecting species, self-generated flows facilitate multiscale active transport, ranging from dissolved molecules and passive particles in the environment to weakly motile coexisting species [13]. Bioconvection-driven mixing has also been observed in natural systems, where it contributes to the homogenization of the local physicochemical environment, highlighting its potential role in thermal transport and homogenization over larger spatial scales [5,14,15]. These observations offer a promising direction to explore how, beyond mass transport, energy transport takes place in self-organised systems [16]. With the growing demand for energy over the past decades [17,18], active matter systems offer an alternative route to explore sustainable thermofluidic transport mechanisms for small-scale heat transfer applications [19].

In conventional thermal systems, a temperature difference across a fluid layer can drive natural convection through the density variations induced by temperature [20,21]. In the presence of motile microorganisms, however, the density stratification arising from collective swimming can either work in support or against thermally driven convection. Early theoretical studies on thermo-bioconvection demonstrated that heating from below favours the onset of bioconvection [22–24]. This coupling introduces a feedback mechanism, where the self-generated fluid flows redistribute heat, while the resulting thermal environment can, in turn, influence the collective organisation of microorganisms [25]. Enhancing convective heat transport within small, confined geometries has been of considerable interest, particularly in the thermal management of small electronic and microfluidic devices [26,27]. Several approaches, including the modification of channel geometries [28], incorporation of nanoparticles [29,30] and externally driven fluid mixing [18], have been explored to improve thermal transport. Velazquez et al. demonstrated that chemically powered, bubble-driven self-propelled microparticles can enhance convective heat transfer by introducing additional fluid motion within the suspension [31]. In this regard, bioconvection hints towards an alternative route to enhance thermofluidic transport through the collective swimming of microorganisms, even under thermal conditions that would otherwise suppress natural convection [5].

Although previous numerical studies have explored heat transfer in suspensions of motile microorganisms in nanofluids [25,32–34], how bioconvective structures regulate thermal transport within confined environments, and emergent thermofluidic coupling remain underexplored. How an imposed temperature gradient, and the geometry of the system, influence the interplay between collective organisation, and heat transfer, is yet to be understood particularly in the context of microbial strategies toward sustainable thermofluidic solutions [19].

In this work, we develop a numerical framework that incorporates microbial swimming dynamics, with Pedley–Kessler reorientation model [35,36]. By coupling the swimming dynamics with fluid flow, cell concentration, and energy transport, we investigate the evolution of bioconvection under imposed thermal gradients. The coupled system of equations is solved using a finite volume method, where an approximate first-moment closure of the Fokker–Planck equation is coupled with the deterministic Pedley-Kessler description of swimming [35] to account for the probabilistic nature of microbial orientation dynamics. We first validate our numerical framework against microscale experimental visualisation and particle image velocimetry (PIV) of microbial bioconvection [13]. Based on the age-dependent swimming speed and reorientation time, we identify the biophysical traits which favor the formation of stable bioconvective plumes, driving hydrodynamic circulation, and thermofluidic transport. We then investigate bioconvection under different thermal gradients by varying the temperature difference between the top and bottom boundaries, as well as by varying the height of the vertical chamber. For all cases, the temperature of the colder surface is maintained at 298 K, while that of the opposite surface is varied. Our results reveal that suspensions of motile microorganisms showing bioconvection outperform both passive cell suspensions and cell-free fluids in thermal mixing, ultimately driving a more homogeneous thermal environment. Interestingly, even beyond the critical thermal Rayleigh number for the onset of natural convection, bioconvection continues to contribute to thermal mixing, enhancing heat transfer by up to 31%. This contribution persists even when the thermal Rayleigh number exceeds its critical value by several orders of magnitude. Finally, using classical heat transfer metrics, such as the convective heat transfer coefficient and the Nusselt number, we quantify the relative enhancement in heat transfer driven by bioconvection for different thermal and bioconvective Rayleigh number combinations.

# 2. MATERIALS AND METHODS

## 2.1. Cell culture

We used the marine phytoplankton *Heterosigma akashiwo* (CCMP3374) as our model organism to experimentally demonstrate bioconvection. For culturing, 2 ml aliquots were collected from the upper 0.5 cm layer of an actively growing, three-week-old mother culture and inoculated into 25 mL of fresh f/2-Si medium inside a UV-sterilised laminar flow hood. The inoculated cultures were maintained in an incubator at 22 °C under a 14:10 h light–dark cycle to mimic natural diel conditions. Both temperature and illumination conditions were kept consistent throughout the culture growth period. All experiments, including cell growth measurements, characterisation of single-cell swimming traits, and imaging of bioconvection, were performed during the light phase between 12:00 and 16:00 h.

## 2.2. Experimental set-up

Bioconvection was imaged in a millifluidic chamber made of polymethyl methacrylate (PMMA), with dimensions of 10 mm in length, 3.3 mm in height, and 2 mm in width. The chamber was mounted on an $xyz$ translation stage and aligned vertically in the plane of gravity. Before each experiment, the culture was gently homogenised to ensure a uniform distribution of cells. Samples were then collected from the top 1 cm of the culture and introduced into the chamber. All experiments were performed during the daytime, between 12:00 and 15:00 h, when the cells show strong negative gravitaxis. Both single-cell and collective dynamics were recorded using a high-resolution camera equipped with a zoom lens (Navitar 6.5× Ultra Zoom, model 1-60191 AD, 12 mm FF). Uniform and consistent illumination was provided by a red LED (630 nm). Individual cells were identified using Python-based image processing (OpenCV), and their positions across consecutive frames were linked using the TrackPy module to reconstruct swimming trajectories. The horizontal ($x$) and vertical ($y$) components of the swimming velocity were subsequently extracted from these trajectories. Measurements were performed across 4 replicates, comprising two biological replicates with two technical replicates each.

## 2.3. Particle image velocimetry (PIV) analysis

To obtain velocity fields due to bioconvection, we performed 2D particle Image Velocimetry (PIV) analysis on our recorded video from experiments, of a single stable plume. The preprocessing and velocimetry analysis on the data were conducted using PIV lab (MATLAB) module. We extracted the velocity field information ($u, v$) corresponds to each co-ordinate ($x, y$) and the further post processing and plots were done via python code. The fast Fourier transform cross-correlation algorithm with 2-pass interrogation (128px, 64px) was set for this analysis in PIV lab. In post-processing we filtered out anomalous vectors, based on standard deviation and local median filter threshold. A time averaged velocity field was obtained from 50 frames, after the plume was stable.

## 2.4. Governing equations, boundary conditions, and numerical framework

The model describes an incompressible Newtonian fluid suspension of bottom-heavy gyrotactic microorganisms undergoing bioconvection first with isothermal condition and then coupled with constant temperature differences between top and bottom plane. The coupled system solve five equations: the continuity equation, the Navier-Stokes momentum equation with Boussinesq dual buoyancy considering bioconvective to thermobioconvective transport, a concentration transport equation for cell number density, a gyrotactic reorientation equation for the mean swimming direction, and an energy equation. The continuum model assumes that the length scale of the bulk motions and concentration distributions is comparatively large relative to cell diameter and typical cell spacing and hence, as a first approximation, the influence of cell microstructures can be neglected. All equations are formulated in two spatial dimensions; the spanwise direction uses a single-cell empty layer as per the standard OpenFOAM 2D formulation. For the same identical chamber, we have performed 3D simulation using high-performance computing facility (HPC) where we observe flow on the aspect ratio similar to the 2D representation and observe similar trends of flow cell redistributions on the larger plane. Moving forward, we consider 2D framework for the present work and aim to extend the 3D representation in future with extensive variations in channel constructions.

$$\nabla \cdot \boldsymbol{u} = \mathbf{0} \tag{1}$$

$$\frac{d\boldsymbol{u}}{dt} + (\boldsymbol{u} \cdot \nabla)\boldsymbol{u} = -\left(\frac{1}{\rho_0}\right)\nabla P + \nu\nabla^2\boldsymbol{u} + \boldsymbol{F_b} \tag{2}$$

$$\frac{dn}{dt} + \nabla \cdot (n\boldsymbol{u}) + \nabla \cdot (nV_c\mathbf{p}) = D_n\nabla^2 n \tag{3}$$

$$\dot{\mathbf{p}} = \frac{1}{B}[\mathbf{k} - (\mathbf{k} \cdot \mathbf{p})\mathbf{p}] + \boldsymbol{\Omega} \times \mathbf{p} + \alpha_0[\mathbf{E} \cdot \mathbf{p} - (\mathbf{p} \cdot \mathbf{E} \cdot \mathbf{p})\mathbf{p}] - 2\mathrm{D_r}\mathbf{p} \tag{4}$$

$$\frac{\mathrm{dT}}{\mathrm{dt}} + (\boldsymbol{u} \cdot \nabla)\mathrm{T} = \mathrm{D_T}\nabla^2\mathrm{T} \tag{5}$$

Where $\boldsymbol{u}$ is the velocity vector and the incompressibility constraint is enforced through the PIMPLE pressure-velocity coupling [37] at each timestep. $P$ is the kinematic pressure, $\rho_0$ is the fluid density, $\nu$ is the kinematic viscosity, and $\mathbf{F}_\mathrm{b}$ is the combined Boussinesq buoyancy body force accounting for both bioconvective and thermal contributions defined as:

$$\mathbf{F}_\mathrm{b} = \beta_\mathrm{B}\mathrm{ng} - \beta_\mathrm{T}(\mathrm{T} - \mathrm{T_{ref}})\mathrm{g} \tag{6}$$

$\mathrm{T_{ref}}$ is the cold wall reference temperature which is also same as the fluid and ambient temperature. $\beta_T$ is the thermal expansion of the fluid and $\beta_B$ is the bioconvective buoyancy parameter. $\beta_B$ is expressed as,

$$\beta_B = nV_{cell}\Delta\rho/\rho_0 \tag{7}$$

Where $\Delta\rho$ is the excess cell density which lies in the range $\sim 50 - 70\ \mathrm{kg}/m^3$. In eq (3), $D_n$ is the diffusivity and $V_c$ is the swimming velocity which we correlate to the individual cell swimming cell velocity.

Eq (4) is updated from deterministic Pedley-Kessler description using approximations from first moment closure of the Fokker-Planck equation for the probability density function of swimming directions on the unit sphere [38]. The fourth term comes from the exact first moment of the rotary diffusion operator acting as a linear decay, driving the orientation back towards equilibrium. For all cases considered here, the gyrotactic parameter ($\chi = \mathrm{BU_{rms}/H}$) lies well below unity confirming that the swimming-direction field adjusts quasi-instantaneously to the local flow. The second- and third-order orientational moments were approximated using mean-orientation products, thus reducing the orientational dynamics to a closed evolution equation for the first moment. The resulting formulation accounts for gyrotactic reorientation under gravity, local fluid rotation, strain-induced orientation and rotary diffusion.

The domain has four wall boundaries where no-slip boundary conditions are imposed for velocity and Robin with zero flux for concentration of species [39]. The pressure boundary condition on all solid walls is specified adjusting the normal pressure gradient to be consistent with the prescribed velocity flux at each wall face. The height of chamber, $\mathrm{h}$ is varied in the range of $3 - 10\ \mathrm{mm}$ where the width of the chamber is kept fixed at $10\ \mathrm{mm}$. At the wall the zero net flux for concentration is maintained and thus,

$$\mathrm{D_n}\left(\frac{\mathrm{dn}}{\mathrm{d\hat{n}}}\right) = \mathrm{n_{wall}} * \mathrm{V_c} * (\mathrm{\hat{n}} \cdot \mathbf{p}) \tag{7}$$

Where $\mathrm{\hat{n}}$ is the outward wall-normal unit vector, $\mathrm{n_{wall}}$ is the near-wall cell concentration. A slip boundary condition is applied to orientation, **p,** at all walls, enforcing zero wall-normal gradient of the tangential components. The initial cell concentration field represents a pre-existing gyrotactic sublayer at the upper boundary, as experimentally observed prior to bioconvective pattern onset. We consider a central nucleation site with concentration twenty times higher than the initial bulk concentration which is $2\ \mathrm{mm}$ wide, $0.25\ \mathrm{mm}$ deep. The effective cell diffusivity is considered constant throughout our analysis. However, future coupling strategies with more robust balancing while matching internal cell fluxes and face boundary fluxes for swimming and advection specifically at the boundary elements are to be further modified to capture accurate dynamics under variable diffusivity conditions.

The coupled system of governing equations is solved using an operator-split finite-volume multiphysics OpenFOAM solver with second-order backward time discretisation for the flow and scalar transport equations, and explicit subcycling for gyrotactic orientation dynamics over orthogonal mesh. The spatial domain is therefore discretised on a structured, wall-graded orthogonal mesh refined towards both boundaries to resolve steep concentration and velocity gradients, with convective fluxes treated by a bounded, flux-limited scheme to suppress spurious oscillations in the cell concentration field. The swimming orientation field $\mathbf{p}\ (\mathrm{x, t})$, representing the mean gyrotactic swimming direction of the cell population at each point in the domain, is advanced deterministically by integrating the Pedley–Kessler reorientation equation, which accounts for the gravitational restoring torque, the local vorticity, and the shape-dependent Jeffery strain-rate contribution through the spheroidicity parameter $\alpha_0$. A purely deterministic description neglects the inherent stochasticity of cell swimming that arises from random flagellar reorientation, Brownian rotational fluctuations, and cell–cell hydrodynamic interactions. To account for these, a rotational diffusivity $D_r$ is incorporated into the orientation equation. Further details on the selected numerical framework, mesh statistics, and grid independence are provided in the *supplementary materials*.

# 3. RESULTS

## 3.1. Spatiotemporal evolution of bioconvective plume

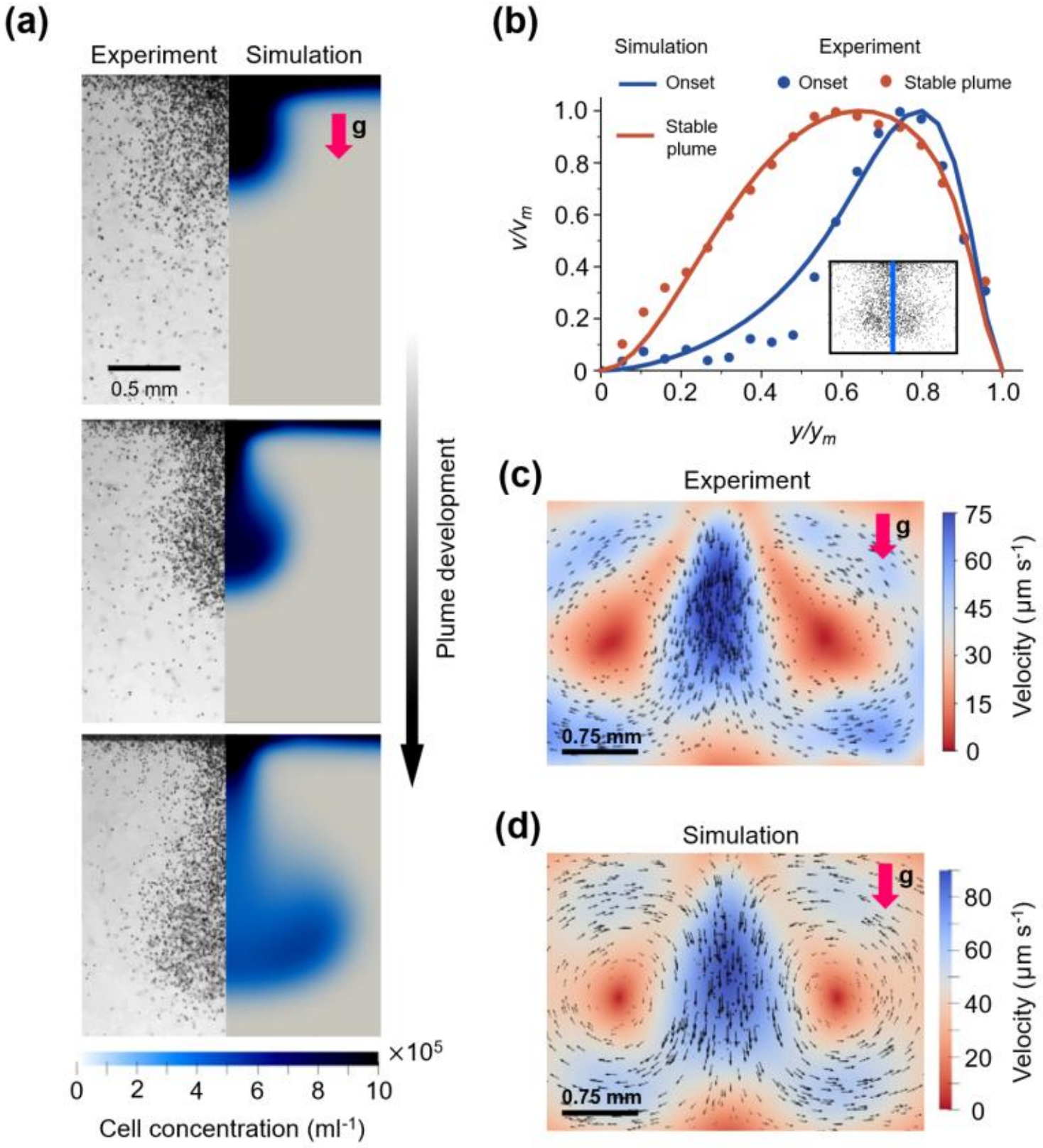

**Fig. 1. Spatiotemporal evolution of a bioconvective plume driven by gravitactic micro-swimmers. (a)** Temporal evolution of a bioconvective plume obtained from experiments (left column of panels), and numerical simulations (right panels). **(b)** Center line velocity profiles (inset indicate the line along which the data was extracted) obtained from experimental PIV measurements (scatter dots) and numerical simulations (solid lines) at two representative time points: the initial stage of plume descent, and the fully developed, stable state. **(c)** Velocity contours of a stable bioconvective plume obtained from experimental PIV measurements. **(d)** Corresponding velocity contours obtained from finite-volume-based numerical simulations.

We experimentally captured the evolution of bioconvection from the plume nucleation to a stable plume state which is characterized by two counter-rotating convection rolls without any further drifting or merging of plumes. Our continuum model fully captures the experimentally extracted flow field signatures. Alongside cell concentration and chamber depth, phenotypic traits play a crucial role in determining the onset of bioconvection. In our *H. akashiwo* cultures, the cell concentration reaches ~ $1.5 \times 10^5$ cells/ml by 240 h of growth. Despite of high cell concentration, strong gravitactic reorientation appears to suppress plume nucleation. By 360 h, bioconvection begins to emerge within our millifluidic confinement, as relatively weaker gravitactic reorientation favors plume nucleation and subsequent development. The single-cell swimming characteristics across different growth stages are summarised in a table in the Supplementary Materials. Among the investigated growth stages, cultures at 504 h showed the most stable bioconvective structures and were therefore selected for further investigation. The cells were uniformly suspended in a millifluidic chamber aligned vertically to image collective motion in the plane of gravity. Owing to their negative gravitaxis, cells swim upwards and accumulate near the top surface, leading to plume nucleation within 1–2 min. Over the next 1 minute, the plume develops into a stable structure, without any lateral drifting, merging, or dispersal. Our continuum model reproduces the spatial evolution of cell concentration during plume nucleation and subsequent development, as shown alongside the experimental observations in Fig. 1(a). To quantitatively compare the experimentally observed and numerically predicted flow fields, we extracted velocity profiles along the vertical center line of the plume, as indicated in the inset of Fig. 1(b). The profiles were obtained at two stages: during the initial plume descent and after the stable plume state. Both the vertical coordinate and plume velocity were normalised by their respective maximum values. The velocity profiles obtained from numerical simulations (solid lines) show good agreement with those extracted from experimental measurements (symbols) (Fig. 1(b)). We further compared the velocity fields from PIV of a plume obtained from experiments (Fig. 1(c)) and numerical simulations (Fig. 1(d)). Both reveal two counter-rotating convection rolls on either side of the central downwelling plume, with characteristic flow velocities ranging between 70 and 80 µm/s. For our simulation, we defined the leading front with the local concentration of $1 \times 10^5$ cells/ml and the onset is when the leading front reaches the $50\%$ of plume height in the full-grown phase. The onset is observed to start at time $\sim 235$ s and in Figure 2, we therefore show the property distribution starting from $235$ s.

### 3.2. Investigating flow structures from finite volume method-based calculations

We simulate the velocity field and the respective vorticity field due to bioconvection. Fig 2 (a) shows the time evolution of the local cell concentration distribution along the center line of the plume (Fig. 2a inset panel). Starting from the onset stage, the plume descends towards the full-grown phase. In the full-grown phase, the concentration homogenies over the plume body while distributing along the horizontal plane reorienting and eventually swimming upward surrounding the plume centers like an inverted tree branching. Fig 2 (b) shows the time evolution of velocity profiles along the chamber height for the selected age established from experiments [13]. The vertical velocity profiles exhibit a near-parabolic shape with maxima located in the upper half of the domain, approximately between $y = 1.5$ mm and $y = 2.0$ mm. When non-linearity is observed such as formation of multiple plumes and consequent merging and demerging, the respective plumes still almost maintain this height variation. This asymmetric positioning reflects the gyrotactic accumulation of cells near the upper wall, where the resulting density inversion drives the strongest downwelling at the plume core and the compensating upwelling return flow peaks below the accumulation layer. For thermal cases later shown, we can observe non-linear influences of the thermal fields depending on the direction and magnitude of the thermal gradients (Figure 5 and

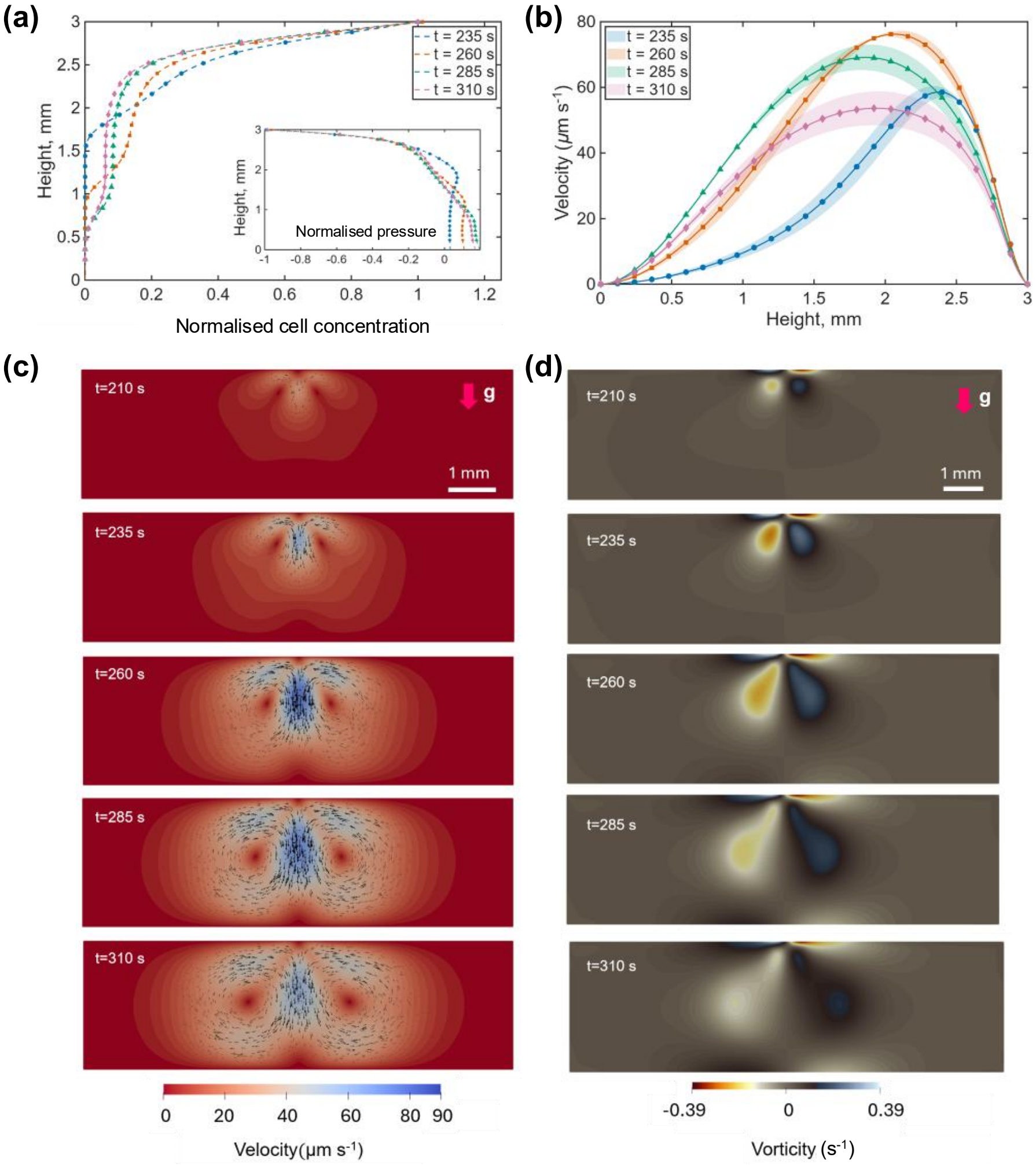

**Fig. 2. Simulation of flow structures during bioconvective plume formation.** **(a)** Normalised center line cell concentration profiles during the evolution of plume - from nucleation to the stable state, shown at 210, 235, 260, 285, and 310 s. The inset shows the corresponding normalised pressure profiles along the height of the domain. **(b)** Temporal evolution of the vertical velocity profiles along the plume center line. **(c)** Velocity contours across the entire domain, capturing the evolution from the initial downwelling to the establishment of a stable bioconvective plume. **(d)** Corresponding vorticity contours at 210, 235, 260, 285, and 310 s.

*Supplementary materials*). Initially at onset stage, cell concentration is distributed maximum at the top and by half of the chamber height, concentration is negligible as compared to top accumulation, which is experimentally realizable. As plume start to develop over time, we see the concentration distribution is evolving across vertical heights. The velocity profile also strengthen this observed phenomenon, where at plume development stage, the profile distribution peaks close to the top of the chamber. As plume develops, the peak of the velocity distribution progressively shift towards the mid of the chamber indicating a stable plume configuration. Fig. 2 (c) and (d) shows the velocity and vorticity contours respectively evolving at the onset of the plume formation. After plumes form for the first time, stability is achieved gradually in terms of the velocity field while the system evolves gradually with the buoyancy force driven downflow getting balanced with the upward swimming populations.

### 3.3 Active thermofluidic redistribution

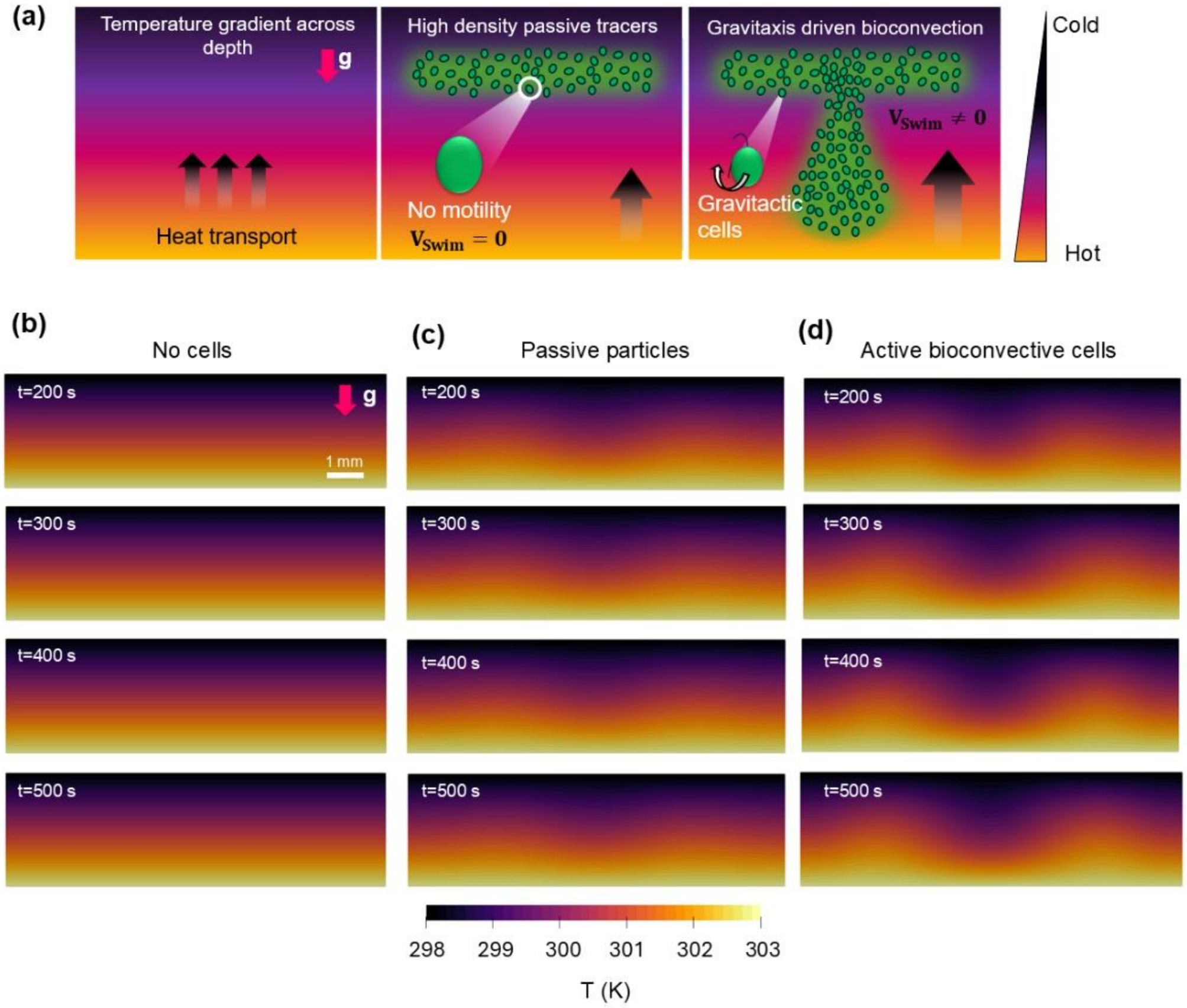

**Fig. 3. Bioconvection drives thermofluidic redistribution. (a)** Schematic illustrations of the three configurations considered to characterise bioconvection-mediated thermal transport: a cell-free suspension medium subjected to a temperature gradient, a suspension of non-motile cells under the same thermal gradient, and a suspension of active gravitactic cells driving bioconvection. Numerical simulations showing the spatiotemporal evolution of temperature fields. **(b)** without cells, **(c)** with non-motile cells, and **(d)** with gravitactic cells driving bioconvection.

As it has been reported in previous theoretical research that the heating from bottom may make the system more unstable, no in-depth analysis of the collective characteristics while resolving the thermal and flow fields is not yet reported. Here, we will start with the cases where the system is heated from below first in the presence of bioconvective species (Hot Bottom with Bioconvection (HBB)), passive cells/particles (Hot Bottom with Passive cells (HBP)), and with no cells at all (Hot Bottom with No cells (HBN)) (Fig. 3a). The base case with no temperature difference between the walls with bioconvective species is denoted as Base Case. Thermal Rayleigh number for the given temperature difference and the chamber height of 3 mm remains below $\sim 1900$ so that the natural convection is not initiated or weakly initiated (when we increase the chamber heights. For hot bottom cases, we keep the temperature of the top surface at 298 K and consider bottom surface at higher temperatures to observe the influence of the temperature differences (0 to 5 K). We performed simulation for this case up to 500 s. At 200 s, bioconvection starts to form, so we compare all the cases within this time frame to show how heat redistributes in active systems, compared to passive ones. The temperature contours were shown over time when the system is with no suspensions is represented in Fig. 3b. When some dense passive particles were initially present on the top, their sedimentation, creates a relatively faster heat redistribution than no-suspension case (Fig. 3c). With bioconvection, driven by gravitactic cells, shows prominently changing temperature contour across these time frames (Fig. 3d).

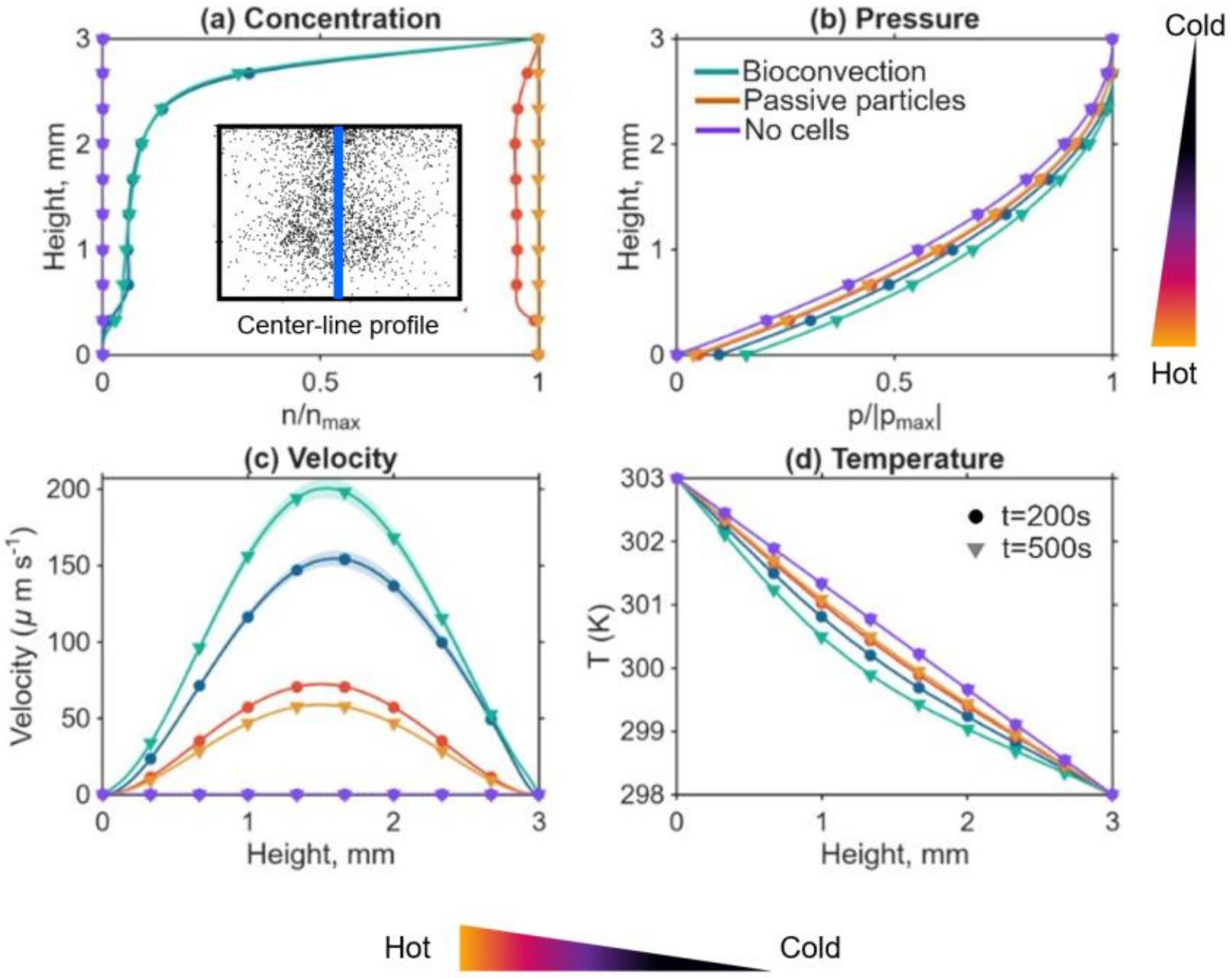

**Fig. 4. Center line profiles of thermofluidic readouts under an imposed temperature gradient.** Comparison of the thermofluidic behaviour of three systems under a temperature gradient: a suspension of active cells driving bioconvection, a suspension of non-motile cells, and a cell-free medium at 200 and 500 s. All profiles are extracted along a vertical center line (inset schematic in panel a), corresponding to the plume axis obtained from simulations. **(a)** Cell concentration distributions, **(b)** pressure profiles, **(c)** velocity profiles, and **(d)** temperature distributions. The triangular colour map schematically represents the imposed temperature gradient across the chamber depth.

Next we compare the thermofluidic behaviour of the bioconvective species with passive cells with no motility and with pure fluid filled chambers under temperature difference of 5 K with bottom plane at a higher temperature. Fig. 4 (a) shows normalised concentration profiles along the vertical centerline of the chamber (shown in Fig. 4 (a) inset) with imposed temperature difference, where the passive cells fall monotonically towards the bottom plane without any visible concentration distribution profiles formed by swimming. The bioconvective species on the other hand is observed to retain its circulation structures with an almost constant concentration profile throughout the plume body (bulk) while increasing concentrations at the upper accumulation region. Fig. 4 (b) shows the normalised pressure distribution along the centerline where maximum pressure distribution is observed for no cell case and minimum for bioconvective species case. Remarkable differences are observed for the velocity along the centerline relative to the passive cells or no cells cases even starting from the onset of the plume formations as portrayed in Fig. 4 (c). At the onset regime, the maximum velocity for bioconvective species is 113% more than the passive cell maximum velocity and at the stable regime (measured at 500 s), maximum bioconvective velocity is 240% more than the passive cell case. Consequently, the temperature profiles (Fig. 4 (d)) reveal a clear departure from the passive cells/particles and linear conduction profile for bioconvective cases. The temperature with active swimming is observed to be 0.88 K lower than the conductive baseline and 0.61 K lower than the passive cell case for such as small chamber configuration, indicating that the bioconvective circulation carries warmer fluid upward more effectively than molecular diffusion alone.

In the next set of simulations, we reversed the imposed temperature gradient, maintaining the top surface at a higher temperature of 303 K and the bottom surface at 298 K. Unlike the bottom-heated configurations, we observed nearly identical temperature distributions across all three cases: a cell-free medium (Fig. 5a), a suspension of passive particles (Fig. 5b), and a suspension of gravitactic cells (Fig. 5c). To understand this behavior, we examined the spatial distribution of cells under the reversed thermal gradient (Fig. 5 d,e). Interestingly, heating from above suppresses the development of prominent bioconvective plume structures. This can be attributed to the formation of a stable thermal density stratification, which counteracts the gravitational instability arising from microbial accumulation near the top surface. A direct comparison with the bottom-heated configurations reveals distinct differences in plume morphology and spatial cell organisation. These observations highlight how the direction of the imposed thermal gradient can regulate collective microbial dynamics and, consequently, their contribution to thermal redistribution.

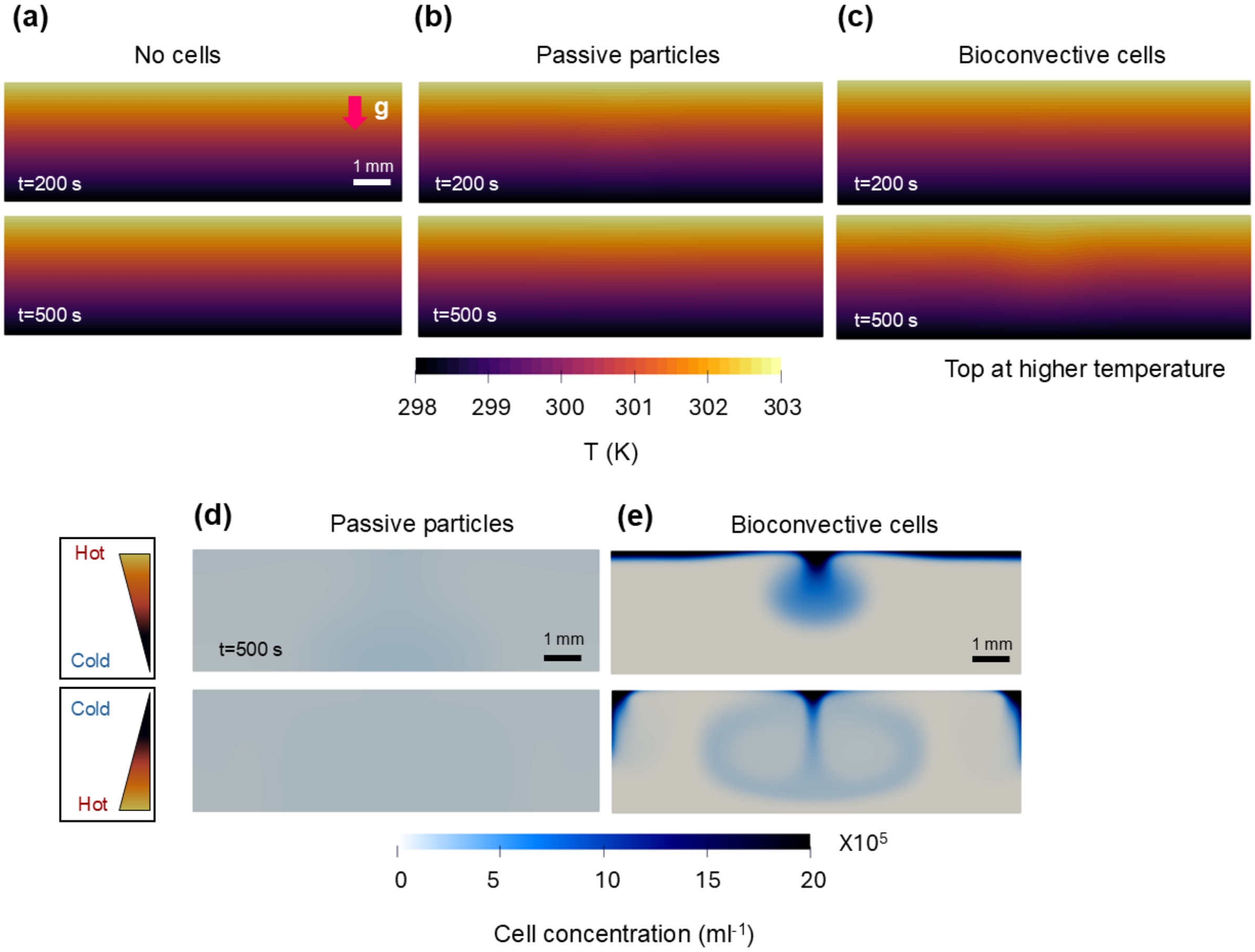

**Fig. 5. Dynamic reorganisation of bioconvective structures upon reversing temperature gradient. (a–c)** Temperature distribution snapshots obtained from simulation at 200 and 500 s for three configurations, with the top surface maintained at a higher temperature. **(d, e)** Comparison of spatial cell distributions and emerging plume structures in active and non-motile cell suspensions under two opposing thermal gradients: heating from the top (upper panels) and heating from the bottom (lower panels).

### 3.4. Stabilisation of thermofluidic fields

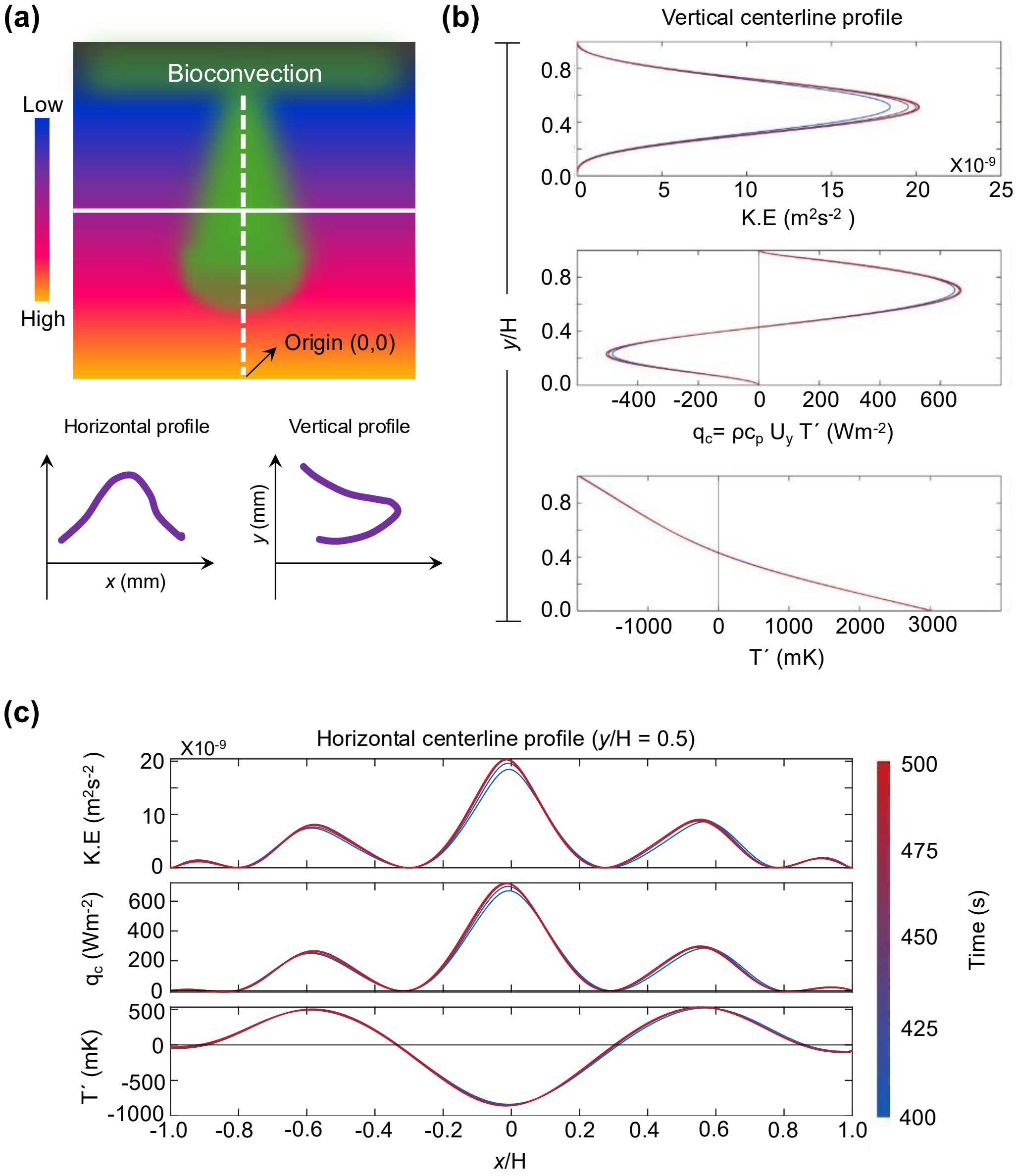

**Fig. 6. Stabilisation of thermofluidic fields following bioconvective plume formation. (a)** Schematic representation of a bioconvective system subjected to an imposed temperature gradient. The two solid white lines indicate the locations of profile extraction: the vertical center line along the plume axis and the horizontal center line at mid-height of the chamber. The temporal variability of thermofluidic properties is quantified along **(b)** the vertical and **(c)** the horizontal center lines. Once the plume is fully developed, the profiles of kinetic energy, fluctuation-driven convective heat flux, and temperature fluctuations exhibit minimal temporal variations, indicating the establishment of a stable thermofluidic state.

To characterise the evolution of the thermofluidic properties, we first investigate the kinetic energy profile, deviation in convective flux (deviation from the mean over the plane), and temperature fluctuations over the horizontal and vertical center line to access an initial idea of their variations over time. Along the vertical center line for HBB at $\Delta T = 5K$, the kinetic energy (KE) profile peaks at $y^* = y/H \approx 0.55 - 0.60$ which is slightly above the center of the chamber, showing a characteristic bioconvection asymmetry arising from the upward swimming bias of the microorganisms along with the fluid coming towards the nucleation point serving the population to downward plume, which preferentially results in higher activity the upper half of the domain (as portrayed in Fig 6 (a)). On the contrary, Fig 6 (b) shows the convective heat flux along the center line is S-shaped, crossing zero at $y^* \approx 0.35$ which belongs in the lower portion. This indicates that in the bottom region, descending warm fluid shows $q_c < 0$, while in the upper portion the descending cold fluid gives $q_c > 0$, with the positive lobe dominating in both height and magnitude to yield a net upward heat transport of approximately $+109 \text{ W m}^{-2}$. The downwelling cold fluid displaces the hot fluid at the bottom with the kinetic energy it has resulting in displacing the neutral $q_c$ point slightly downward. The temperature fluctuation $T' (= T - \langle T \rangle_{line})$ along the center line is nearly linear, where the bottom part shows larger deviation. The horizontal mid-height profiles reveal a fully developed, almost stationary bioconvection thermal mixing pattern from 400 s onwards. However, temporal variation of the thermofluidic fields may vary depending on the instantaneous fluid mixing while dynamically interacting with thermal fields. Three distinct peaks appear at $x^* = x/W \approx -0.6, 0,$ and $+0.6$ for kinetic energy over the horizonal midplane, identifying high energy regions crossing the mid-plane with a lateral wavelength of approximately 4 mm surrounding the plume. The convective heat flux $q_c$ is shown in Fig 6 (e) on all three locations: at the flanking positions, upward-moving warm fluid has velocity $U_y > 0$ and $T' > 0$, while at the central downwelling regime $(x = 0)$, both $U_y < 0$ and $T' < 0$, so their product remains positive. The temperature fluctuation $T'$ reaches $\pm 22 \text{ mK}$, with a spatially alternating pattern of warm upwellings and cool downwellings confirming active lateral thermal mixing pushed by the downwelling plume followed by their reorientation. For the CBB with $\Delta T = 5$ K case, the same diagnostics reveal a qualitatively different and far weaker flow state with comparatively larger variabilities. The mid-height KE is drastically smaller than HBB (20 times smaller) with small peaks almost merging with the primary one, and all three profiles have slightly more fluctuations while comparing to HBB case.

### 3.5. Energy, mixing, and heat transfer due to self-generated flows

To characterize the coupled hydrodynamic and thermal state of the bioconvective system, we analyzed time averaged thermofluidic parameters across horizontal sampling lines spanning $y^* = 0 \text{ to } 1$ as shown in Fig 7. Kinetic energy density quantifies the intensity of fluid motion at each height and distinguishes regions of active convective overturning from near-quiescent layers at each horizontal plain through the domain. The HBB $\Delta T = 5$ K case (dark blue triangles) shows differentiating characteristics while compared to every other case. This case clearly surpasses $\Delta T = 3.5$ K with clear distinction and sudden rapid increase. Its kinetic energy density reaches $\sim 6 \times 10^{-9} \text{ m}^2 \text{ s}^{-2}$, more than three orders of magnitude above $\Delta T = 3.5$ K case with HBB with a pronounced asymmetric peak displaced into the upper half of the domain ($y/H \approx 0.8$) as shown in Fig. 7 (a), a direct signature of the swimming and reorganising of gyrotactic cells that preferentially energize the upper layer. Moving forward, to quantify the stability of this vertically displaced plume configuration for different cases, we estimate the Brunt–Vaisala frequency squared, $N^2 = g\beta(dT/dy) - g\beta_T(dn/dy)$, that measures the net static stability of the fluid column [40,41]. Negative $N^2$ signals convective instability driven by either thermal buoyancy or the solutal (cell-concentration) contribution.

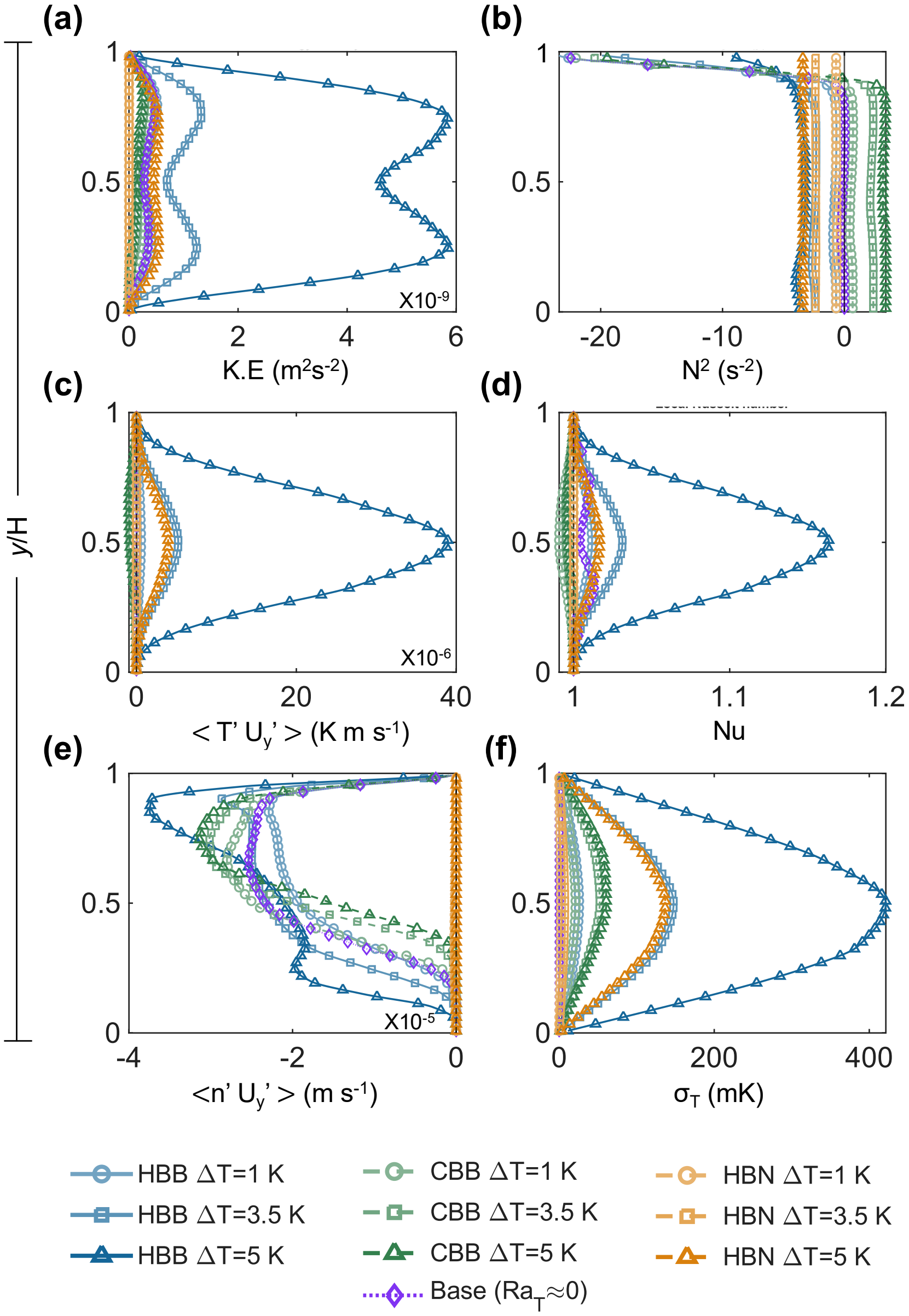

**Fig. 7. Comparative flow and transport dynamics under imposed thermal gradients.** Horizontally averaged vertical profiles of hydrodynamic and transport statistics in a 3 mm-high chamber, time-averaged over 400-500 s. Results are presented for bioconvective systems with a high temperature bottom boundary (HBB, indicated by light blue solid line) and a cold temperature boundary (CBB, indicated by light green solid line), and a system with a high temperature bottom boundary in no-bioconvection (HBN). All three cases are investigated at imposed temperature differences of $\Delta T$ = 1, 3.5, and 5 K, alongside the reference case. **(a)** Kinetic energy distribution, **(b)** Brunt–Väisälä stability parameter, **(c)** convective heat flux associated with horizontal fluctuations, showing the highest magnitude in the bioconvective system, **(d)** local Nusselt number profiles, **(e)** convective cell flux, and **(f)** temperature fluctuation intensity.

The $N^2$ profile is strongly negative throughout the mid-layer for HBB $\Delta T = 5$ K, demonstrating sustained convective instability, while $\sigma_T$ peaks near 400 mK, roughly 4–8 times larger than the HBN cases, revealing intense thermal plume activity and large-scale overturning (Fig. 7b). The convective heat flux, $\langle T'U_y' \rangle$, portrays the correlation between temperature and vertical velocity fluctuations and directly measures how efficiently thermal energy is transported across the layer beyond the conduction baseline over the same plane where the local Nusselt number profile $Nu(y)$ normalises this convective flux by the conductive reference and quantifies the enhancement of heat transfer at each height. The cell convective flux $\langle n'U_y' \rangle$ characterises how the swimming-cell concentration fluctuations are coupled to the vertical flow, revealing whether cells are preferentially entrained into upwellings or downwellings. Finally, the temperature fluctuation intensity measures the root-mean-square departure of temperature from its time-mean and serves as a direct indicator for the potency of thermal plume activity and mixing. Consequently, Fig. 7 (c) shows correlating convective heat flux reaching $\sim 40 \times 10^{-6}$ K m $s^{-1}$ with a broad positive lobe through the bulk, driving a local Nusselt number that peaks near ~1.17 around $y/H \approx 0.7–0.8$, a ~17% enhancement above conduction that is entirely absent in the no-cell HBN reference at the same $\Delta T$. The cell convective flux $\langle n'U_y' \rangle$ for the HBB cases is negative throughout, indicating that cell-concentration fluctuations are negatively correlated with vertical velocity as shown in Fig 7 (e) and (f). Taken together, the horizontal-profile data show that bioconvection under bottom heating at $\Delta T = 5$ K fundamentally transforms the flow from a weakly convective to a strongly bioconvection-dominated regime, with heat transfer enhancement, large-scale overturning kinetic energy, and thermal fluctuation intensity that far exceed anything achievable by thermal buoyancy alone at this Rayleigh number.

The HBB $\Delta T = 5$ K case (dark blue triangles) shows differentiating characteristics while compared to every other case. This case clearly surpasses $\Delta T = 3.5$ K with clear distinction and sudden rapid increase. Its kinetic energy density reaches $\sim 6 \times 10^{-9}$ $m^2$ $s^{-2}$, more than three orders of magnitude above $\Delta T = 3.5$ K case with HBB with a pronounced asymmetric peak displaced into the upper half of the domain ($y/H \approx 0.8$) as shown in Fig. 7 (a), a direct signature of the swimming and reorganising of gyrotactic cells that preferentially energize the upper layer. Fig. 7 (b) shows correlating convective heat flux reaching $\sim 40 \times 10^{-6}$ K m $s^{-1}$ with a broad positive lobe through the bulk, driving a local Nusselt number that peaks near ~1.17 around $y/H \approx 0.7–0.8$, a ~17% enhancement above conduction that is entirely absent in the no-cell HBN reference at the same $\Delta T$. The $N^2$ profile is strongly negative throughout the mid-layer for HBB $\Delta T = 5$ K, demonstrating sustained convective instability, while $\sigma_T$ peaks near 400 mK, roughly 4–8 times larger than the HBN cases, revealing intense thermal plume activity and large-scale overturning. The cell convective flux $\langle n'U_y' \rangle$ for the HBB cases is negative throughout, indicating that cell-concentration fluctuations are negatively correlated with vertical velocity as shown in Fig. 7 (e) and (f). Taken together, the horizontal-profile data show that bioconvection under bottom heating at $\Delta T = 5$ K fundamentally transforms the flow from a weakly convective to a strongly bioconvection-dominated regime, with heat transfer enhancement, large-scale overturning kinetic energy, and thermal fluctuation intensity that far exceed anything achievable by thermal buoyancy alone at this Rayleigh number.

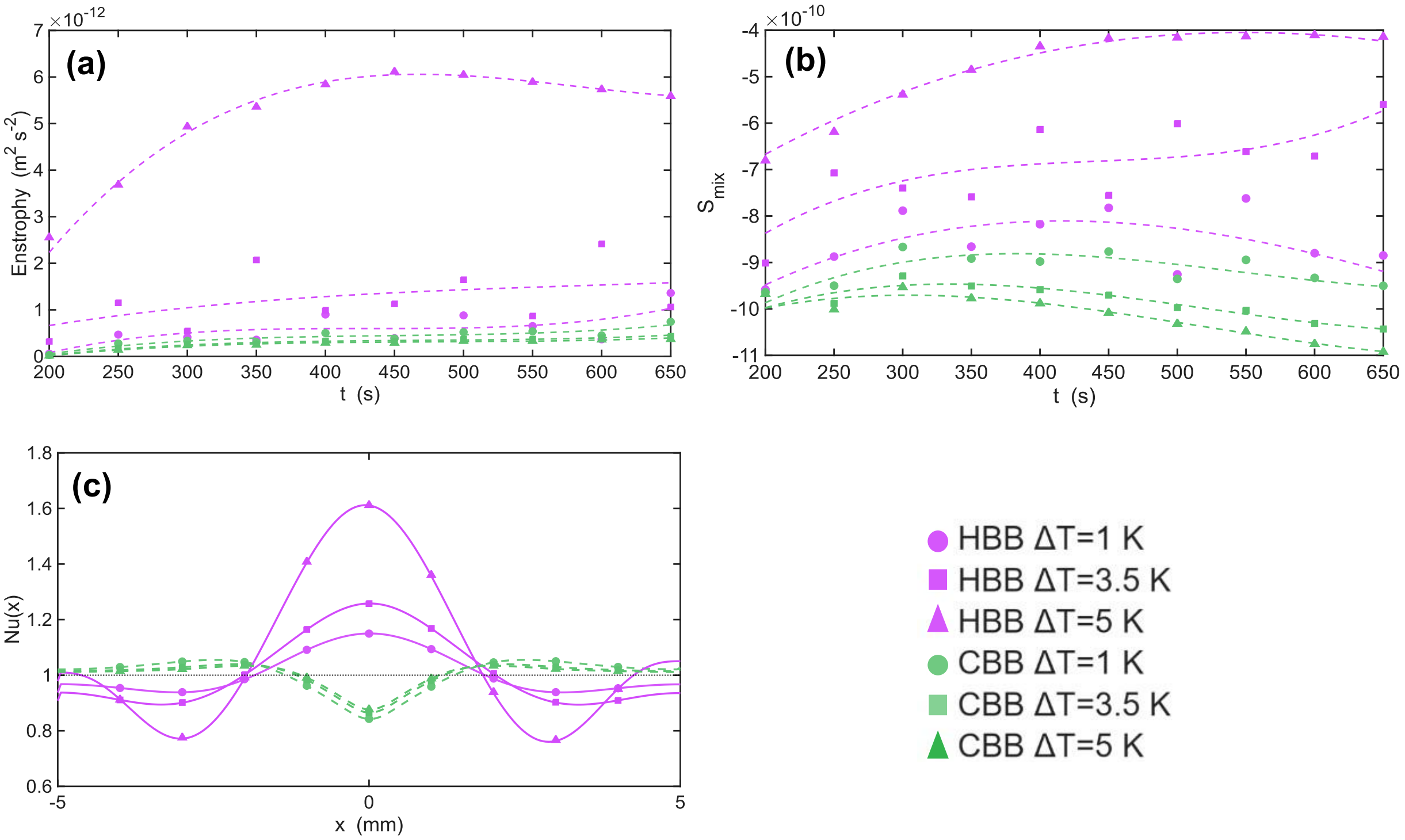

**Fig. 8. Bioconvection enhances heat transfer.** Comparison of **(a)** enstrophy, **(b)** mixing entropy, and **(c)** local Nusselt number distributions across the different thermal configurations. The bottom-heated bioconvective system (HBB) exhibits the highest values across all three metrics, highlighting the role of bioconvection in enhancing vortical activity, mixing, and convective heat transport.

We show how the interplay between bioconvective cell motility and bottom-wall heating reshapes both the global flow dynamics and the spatial distribution of wall heat transfer. Fig. 8(a) shows that the enstrophy, which is a volume-integrated measure of rotational kinetic energy density proportional to the square of vorticity, rises steeply with increasing $\Delta T$ only in the hot-bottom bioconvection (HBB) cases. Here, the motivation is to characterise how bioconvection driven dynamics can introduce overall mixing enhancement throughout the whole chamber for different considerations. For $\Delta T = 5$ K, the enstrophy grows to $\sim 6 \times 10^{-12}$ $m^2$ $s^{-2}$, peaks near $t \approx 400$ s, and then gradually asymptotes, a signature of large-scale bioconvective rolls that form, saturate, and partially reorganise as the cells redistribute and thermal buoyancy weakens the density contrast that initially drove them. Compared to $\Delta T$ of 1 and 3.5 K, 5 K of temperatures difference can successfully inject considerably much higher enstrophy in the chamber. On the contrary, cold-bottom (CBB) enstrophy is an order of magnitude lower and essentially flat across all $\Delta T$ levels showing almost negligible differences in agreement with intuition developed from previous theoretical calculations [42]. The stably stratified thermal background (cool near the bottom, warm near the top) suppresses the gravitational instability needed to sustain vortical structures, so even the upward swimming of cells cannot overcome the damping imposed by the opposing density gradient and the plume remain confined within the top part of the chamber for 3 mm height. Figure 8 (b) reinforces this picture through the mixing entropy $S_{mix} = \int n \ln(n) \, dV$. For HBB, $S_{mix}$ trends upward towards zero, indicating that bioconvection progressively homogenises the cell suspension and the rolls rigorously redistribute cells away from their initial accumulation layer. For CBB, $S_{mix}$ drifts in the opposite direction, becoming increasingly negative over time: without destabilising thermal assistance, pushing cells to accumulate in an upper gyrotactic focusing layer. Fig. 8 (c) portrays the local Nusselt number, $\mathrm{Nu}$ where it can be observed that the HBB $\mathrm{Nu(x)}$ profile is bell-shaped, peaking at $\mathrm{x} \approx 0$ ($\mathrm{Nu} \approx 1.6$ at $\Delta \mathrm{T} = 5\ \mathrm{K}$) and falling toward the lateral boundaries. This is a direct footprint of the dominant central downwelling plume characteristic surrounded by two-roll bioconvective collective swimming patterns. Within a bioconvective downwelling region, cool suspension descends towards the bottom wall at the plume flanks, steepening the near-wall temperature gradient and hence locally elevating $\mathrm{Nu}$**.** The warm fluids are swept away sideways and then carried away towards the upward directions also observed visually in Fig. 3 (d). The CBB $\mathrm{Nu(x)}$ profiles remain spatially flat and close to unity across the full width, confirming that stable stratification not only suppresses overall heat transfer enhancement but also eliminates the development of bioconvective circulation.

### 3.6. Trade-offs in bioconvection driven heat transport

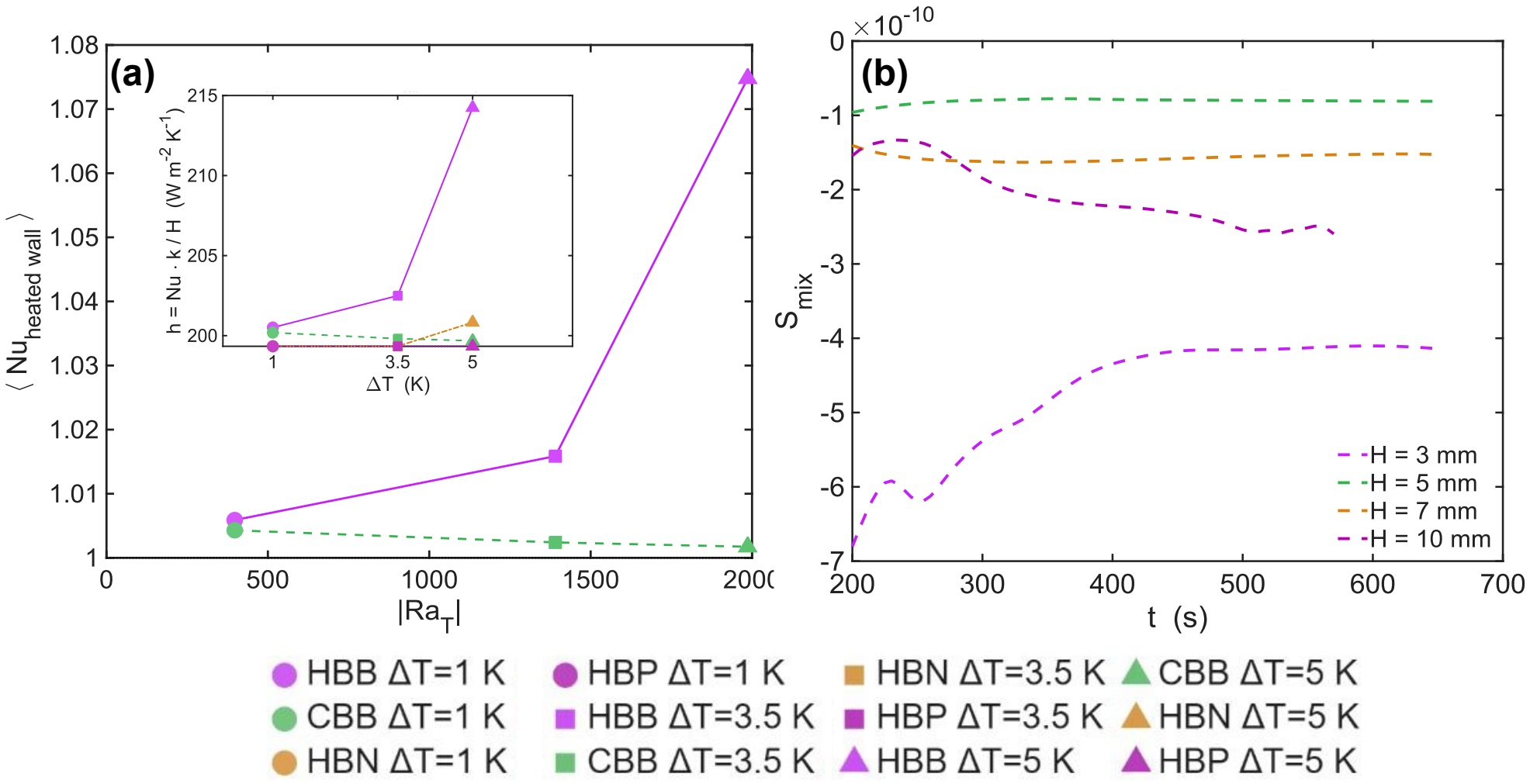

**Fig. 9. Geometry and temperature modulate bioconvection-driven heat transfer.** The near-wall heat transfer is evaluated in the vicinity of the heated boundary, irrespective of whether heating is imposed from the top or bottom. **(a)** Comparison of Nusselt numbers across different configurations, with the bottom-heated bioconvective system (HBB) showing the highest values. The inset shows the corresponding convective heat transfer coefficients, following a similar trend. **(b)** Temporal evolution of mixing entropy for HBB systems at chamber heights of 3, 5, 7, and 10 mm, evaluated from 200 s onward.

Figure 9 (a) presents the temporal evolution of the time-averaged bottom-wall Nusselt number, $\langle \mathrm{Nu_{bot}} \rangle$, as functions of the thermal Rayleigh number, $\mathrm{Ra_T}$, for the cases with 3 mm with varying temperature difference from 1K to 5K. The height here is kept constant first which shows that with temperature difference HBB cases are substantially more sensitive while compared to CBB cases. The inset of Fig 9 (a) shows similar trend in convective heat transfer coefficient. However, the moment we change the chamber height, the situation changes drastically. With variation in height from 3 mm to 10 mm, the mixing entropy does not vary monotonically with increase in chamber height as with change in height.

Rayleigh number changes rapidly (as $\mathrm{Ra} \approx H^3$) while interrupting the dominance of bioconvection. As the chamber height increases to $H$ = 5 mm, $\mathrm{S_{mix}}$ stabilises near zero and remains temporally invariant, signifying a well-organised, statistically stationary bioconvective roll structure that sustains near-uniform cell distribution throughout the domain even at $\mathrm{Ra_T}/\mathrm{Ra_{crit}} \approx 5$. Correspondingly, $\langle \mathrm{Nu_{bot}} \rangle$ rises substantially to approximately 2.35, demonstrating constructive coupling between thermal and bioconvective buoyancy forces in this cooperative regime. Furthermore, the H = 7 mm case with $\mathrm{Ra_T}/\mathrm{Ra_{crit}} \approx 14.8$ produces the astonishing heat transfer enhancement with $\langle \mathrm{Nu_{bot}} \rangle \approx 2.97$. On the contrary, a qualitatively distinct behavior emerges at H = 10 mm ($\mathrm{Ra_T}/\mathrm{Ra_{crit}} \approx 43$), where $\langle \mathrm{Nu_{bot}} \rangle$ decreases to approximately to 2.78 despite a nearly threefold increase in $\mathrm{Ra_T}$ relative to the H = 7 mm case as shown in Fig. 10 (a) and (b). On the contrary, maximum heat transfer enhancement is observed for height 10 mm with temperature difference of 3.5 K with $\mathrm{Nu}$ of more than 3 which hints that for $\Delta \mathrm{T} = 3.5\ \mathrm{K}$, the bioconvection still can largely influence the thermofluidic fields. For $\Delta \mathrm{T} = 5\ \mathrm{K}$ and height of 10 mm, the convective field starts to get dominated by natural convection. This non-monotonic variation of $\langle \mathrm{Nu_{bot}} \rangle$ with chamber height constitutes another central finding of this systematic study that demarcates the bioconvection dominating thermal mixing in confined environment.

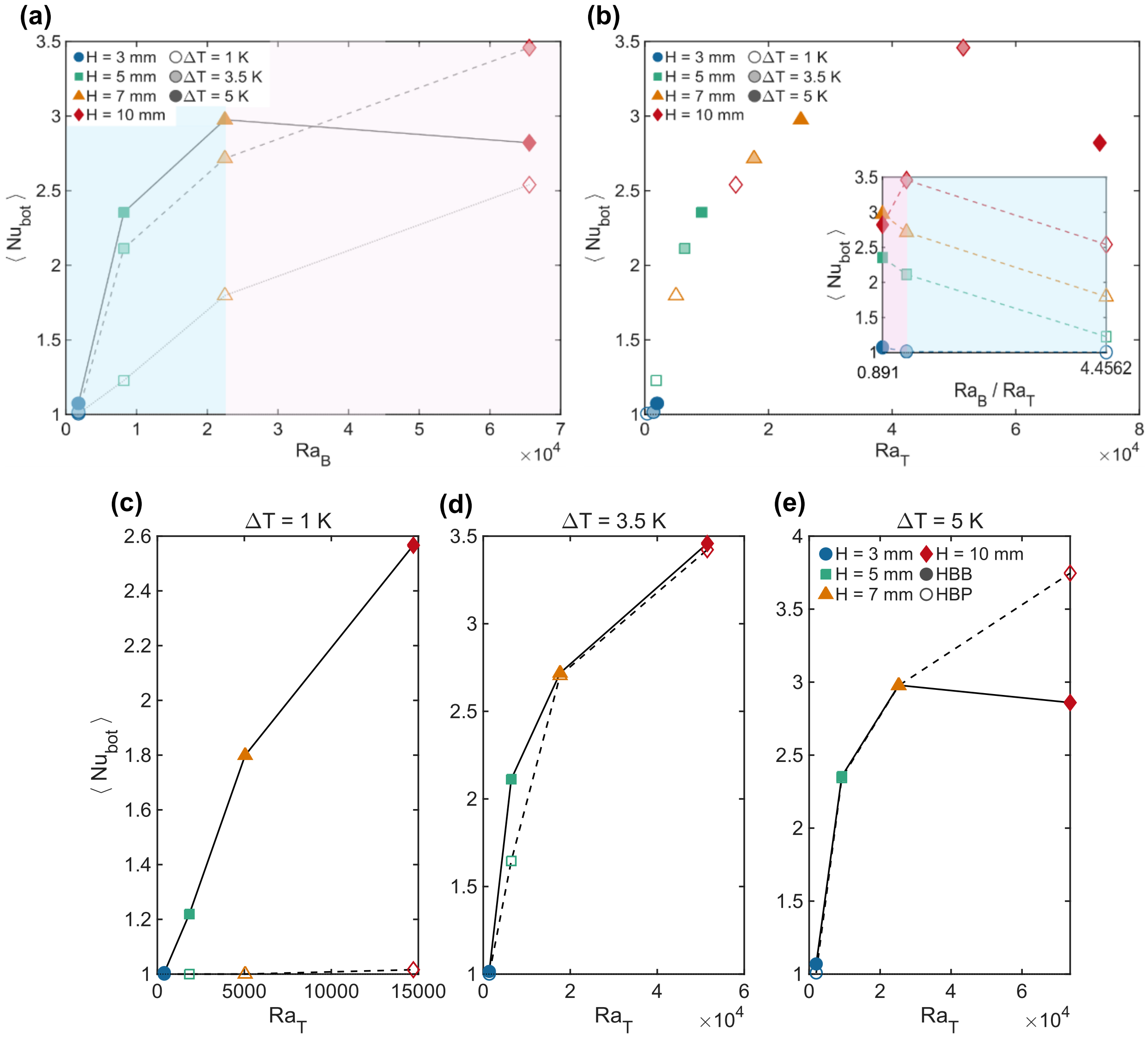

**Fig 10. Bioconvective mixing with varying Rayleigh number. (a)** Nusselt number near the hot plate increases with temperature difference and chamber height. Situation changes when $Ra_T$ is more than $2.2 \times 10^4$ and chamber height is 10 mm. **(b)** $Nu_{bot}$ is increasing with $Ra_T$ till $Ra_T \sim 5 \times 10^4$. The inset shows demarcation of two regions with $Ra_B/Ra_T$. Below $Ra_B/Ra_T \sim 1$ the bioconvective enhancement to heat transfer show non-intuitive nature. **(c-e)** $Nu_{bot}$ vs $Ra_T$ for three temperature differences showing substantial heat transfer enhancement driven by bioconvection for temperature difference of even up to 3.5 K while comparing to passive cells and pure fluid systems.

To unravel this complex interplay of microorganism collective motion driven convective flow fields and thermal buoyancy driven natural convection, we take an attempt to investigate the degree of heat transfer enhancement as varying with bioconvective and thermal Rayleigh number. Fig. 10 (a) shows time averaged Nusselt number over the bottom region of the chamber varying with the bioconvective Rayleigh number ($Ra_B$). For all temperature differences, Nu is observed to increase with $Ra_B$ except for 10 mm height with $\Delta T = 5$ K (with $Ra_B \approx 6.5 \times 10^4$ and $Ra_T \approx 7.5 \times 10^4$) as shown in Fig. 10 (a) and (b). The swimming microorganisms largely influence the mixing of the fluid while transferring heat from bottom compared to passive particle case with significant differences in Nu for various $Ra_T$ as shown in Fig. 10 (a-c). The difference is significant for temperature differences up to 3.5 K. Although, with increase in height, the differences in heat transfer enhancement almost vanish for height of 7 and 10 mm. However, when we compare the Nu variation with $Ra_T$ while comparing with passive cell/particle case, we observe monotonic increase of Nu with $Ra_T$ even for temperature difference of 5K for passive case with chamber height up to 7 mm whereas bioconvection results in sudden drop in Nu for 10 mm height as shown in Fig 10 (c). It clearly indicates that bioconvection is hindering heat transport in this case compared to passive particle case.

## DISCUSSION

Our observations show that the collective motion of microorganisms influences the overall flow dynamics, mixing, and thermal transport in active microbial systems. The higher kinetic energy in bioconvective systems reflects stronger fluid circulation compared with the control cases, while the enstrophy captures the rotational strength of the bioconvective rolls and their interaction with thermally driven flows. The mixing entropy, on the other hand, allows us to quantify how the spatial distribution of cells changes under different thermal conditions, from densely concentrated plumes at lower thermal forcing to a more homogeneous cell suspension when thermal and bioconvective flows act together. Taken together, these observations suggest that microbial motility play a significant role in determining the thermofluidic transport properties of the system through collective organisation.

Increasing the chamber height from 3 to 10 mm at a fixed temperature difference of 5 K reveals an interesting dependence of heat transfer on the geometry of the system. Both the thermal and bioconvective Rayleigh numbers scale with $H^3$, maintaining a constant ratio of approximately 0.9 across the investigated chamber heights. Although increasing the chamber height strengthens both instabilities, the resulting heat transfer does not necessarily increase. The Nusselt number at the heated bottom surface reaches its maximum at a chamber height of 7 mm and subsequently decreases at 10 mm. This reduction appears to be associated with the emergence of more complex flow structures at higher thermal Rayleigh numbers, which interfere with the otherwise organised bioconvective circulation. This observation suggests that stronger convective instabilities may not always favor heat transfer enhancement, particularly when the coherence of the bioconvective flow structures is lost. By varying both the chamber height and the imposed temperature difference, we establish an initial understanding of the physical conditions under which bioconvection is most effective in enhancing heat transfer. However, the evolution of plume structures and their interaction with thermal convection at higher Rayleigh numbers warrant further investigation.

From an application perspective, the non-monotonic dependence of the Nusselt number on chamber height suggests that there is scope for optimising the geometry of thermal systems to benefit from bioconvection-driven heat transfer. Another interesting direction would be to investigate how bioconvective structures respond to time-varying thermal conditions. Such fluctuations are commonly encountered in natural aquatic environments during diurnal temperature variations, as well as in engineering systems subjected to intermittent heat loads. At the same time, in natural systems wind driven shear promotes fluid circulation and microbial reorganization. In extreme turbulent environment microbial populations show adaptive gravitactic strategies [43] and nutrient limitation can lead to weaker phenotypic behavior [44]. Such fluctuations in swimming traits can have an important implication on thermo-bioconvection coupling. Whether microorganisms can sustain their collective motion under such conditions or re-establish organised flow structures following thermal disturbances remains an open question of both ecological and engineering relevance. More broadly, our study provides insights into how the thermal environment and collective microbial dynamics influence each other. While the thermal Rayleigh number determines the strength of the thermally driven instability, the bioconvective Rayleigh number characterises the ability of a microbial suspension to generate its own buoyancy-driven circulation. Depending on the direction and strength of the imposed thermal gradient, these two mechanisms can either support or compete, leading to different collective flow structures and transport characteristics. This work provides a starting point for designing future experiments and identifying conditions favorable for bioconvective heat transfer. In living microswimmers, temperature variations can induce physiological stress and alter swimming behaviour. Further experiments are therefore needed to understand how microorganisms respond to changing thermal conditions and how these responses influence their collective dynamics. Thermally resilient microorganisms or synthetic microswimmers could be promising candidates for further exploring self-generated thermofluidic transport and its potential applications in thermal management. In the longer term, these findings could inform the development of biohybrid thermal management systems, such as microfluidic heat exchangers, living thermal interface materials, or microalgae-based cooling devices, where collective microbial swimming provides an additional mechanism for convective heat transport without relying on external mechanical pumping.